\documentclass[journal=jacsat,manuscript=communication]{achemso} 
\setkeys{acs}{articletitle=true}
\usepackage{epsf}
\usepackage{ifthen}
\usepackage[usenames]{color}
\usepackage{amssymb,mathbbol,amsmath,amsbsy}
\usepackage{amsfonts}
\usepackage{dsfont}
\usepackage{amsmath}
\usepackage[table]{xcolor}  % Enables table color
\usepackage{subfigure, epsfig}
\usepackage{graphics, graphicx}
\usepackage{bm,dcolumn}
\usepackage[utf8x]{inputenc}
\usepackage[T1]{fontenc}
\usepackage{threeparttable}\usepackage{textcomp}
\usepackage{siunitx}
\usepackage{subcaption}
\usepackage{verbatim}

\usepackage{adjustbox}

\usepackage[normalem]{ulem} 

\usepackage{textcomp}
\usepackage{siunitx}
\makeatother

\SectionsOn
\SectionNumbersOn

\title{
The Phase Diagram of Piecewise-Linearity-Based Optimal-Tuning Outcomes in Dielectric-Screened Range-Separated Hybrid Functionals
}

\author{Slater T. Bakenhaster}
\affiliation{Kent State University, Department of Chemistry and Biochemistry, Kent, OH 44242 USA}
\author{Barry D. Dunietz}
\affiliation{Kent State University, Department of Chemistry and Biochemistry, Kent, OH 44242 USA}
\email{bdunietz@kent.edu}

\begin{document}

\begin{abstract}

Mitigating self-interaction error (SIE) and recovering piecewise linearity (PWL) of the total energy remain central challenges in the development of density functional approximations. Optimally tuned range-separated hybrid (RSH) functionals address these challenges through frontier-orbital alignment with electron removal and addition energies. In dielectric environments described by the polarizable continuum model (PCM), dielectric-screened RSH (SRSH) functionals mitigate the collapse of the optimal range-separation parameter encountered with conventional RSH functionals. Yet the physical principles underlying optimal-tuning behavior remain unclear.

We investigate SRSH--PCM optimal tuning as a function of the short-range exact-exchange weight $\alpha$ and dielectric constant $\varepsilon$, identifying, in addition to the familiar finite optimal-tuning and collapse regimes, a previously unreported blow-up regime of the range-separation parameter $\omega$. 
The resulting phase diagram identifies a critical weight $\alpha_c$ at which finite optimal tuning is achieved across dielectric environments.
This value agrees with those obtained independently from minimization of the frontier-orbital alignment error with respect to the exact-exchange weight in the global-hybrid limit, minimization of the SRSH--PCM tuning error, and recovery of PWL. The agreement among these {\em four} values establishes a characteristic $\alpha_c$ determined by the molecular system and functional rather than the dielectric environment. These findings demonstrate the central role of PWL in minimizing the tuning error and defining the boundaries between tuning regimes.

\end{abstract}

Accurately relating frontier-orbital energies to the corresponding electron removal and addition energies remains a pervasive challenge in approximate density functional theory (DFT).
This challenge arises from two fundamental errors of approximate exchange--correlation functionals: incomplete cancellation of electron self-interaction and violations of piecewise linearity (PWL) of the total energy with respect to fractional electron number.\cite{perdew-prb-81,perdew-prl-82,mori-prl-08,cohen-prb-08,kraisler-prl-13,zhao-jcp-16,kronik-pccp-20,burgess-prl-24}

\begin{figure}[!hbtp]
    \centering
    \includegraphics[width=0.9\linewidth]{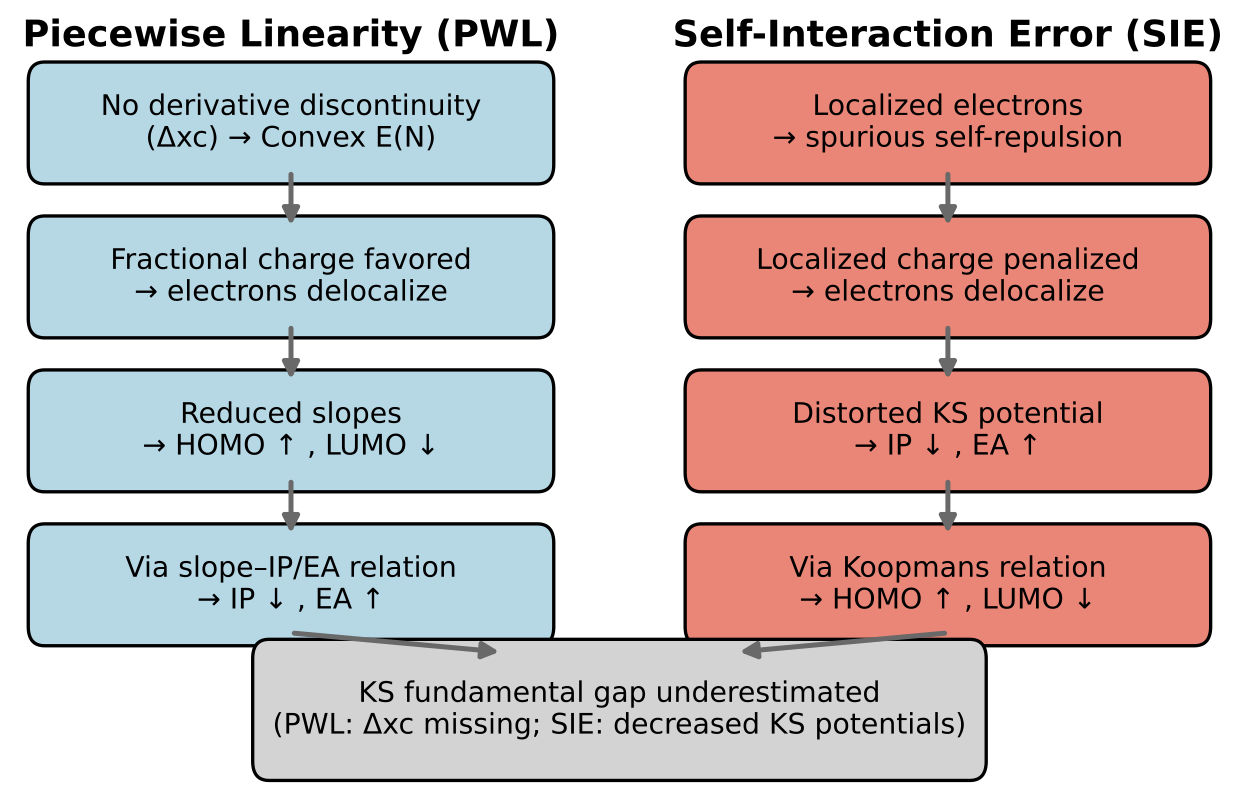}
    \caption{
    {\bf Mechanisms in traditional DFT that promote delocalization and collapse of the fundamental gap.}
    Schematic illustration of the mechanisms by which
self-interaction error (SIE) and deviations from piecewise
linearity (PWL) contribute to the underestimation of the
fundamental gap in approximate DFT.
}
    \label{fig:sie_pwl_graphic}
\end{figure}

The self-interaction error (SIE) arises from the incomplete cancellation of the unphysical Coulomb interaction of an electron with its own charge density by approximate exchange--correlation functionals.\cite{perdew-prb-81} As outlined in Figure~\ref{fig:sie_pwl_graphic}, the resulting spurious self-repulsion introduces an error in the total energy that penalizes charge localization and favors electron delocalization.\cite{cohen-s-08,kraisler-prl-13} 
Through the functional derivative of the energy with respect to the electron density, this spurious self-repulsion affects the effective Kohn--Sham potential and hence the orbital energies, contributing to discrepancies between the ionization potential (IP) and electron affinity (EA) and their associated frontier-orbital energies.

Violations of PWL of the total energy with respect to electron number provide another mechanism underlying electron delocalization and errors in frontier-orbital energies in approximate DFT.\cite{perdew-prl-82,burgess-prl-24} In exact DFT, the total energy varies linearly between integer electron numbers, with its slope changing discontinuously from $-IP$ to $-EA$ at the integer electron number $N$. The smooth, explicit density dependence of widely used semilocal functionals essentially eliminates the exchange--correlation derivative discontinuity (DD), and these functionals exhibit convex curvature of the total energy.\cite{mori-prl-08,cohen-prb-08,zhao-jcp-16,burgess-jcp-23} As outlined in Figure~\ref{fig:sie_pwl_graphic}, the spurious curvature favors fractional charge and electron delocalization. 
The curvature also introduces errors in the slopes of the total energy at integer electron numbers, which, through Janak's theorem, lead to discrepancies between the IP and EA and their associated frontier-orbital energies.\cite{janak-prb-78,cohen-s-08,stein-jpcl-12}

Although SIE and violations of PWL both lead to discrepancies between frontier-orbital energies and electron addition and removal energies, they reflect different aspects of the approximations to the energy functional. Their effects on orbital energies can be understood through the functional derivative with respect to the electron density and the derivatives with respect to orbital occupations, respectively. 
The two effects are closely related and can be alleviated through modifications of the exchange--correlation functional.\cite{kronik-pccp-20}

Mitigating SIE and violations of PWL is a central motivation for employing range-separated hybrid (RSH) functionals and their optimal tuning.\cite{baer-prl-05,baer-arpc-10,kronik-jctc-12,fabrizio-jcp-20}
In these functionals, the Coulomb interaction is partitioned into short-range (SR) and long-range (LR) components,\cite{iikura-jcp-01,tawada-jcp-04,baer-prl-05,rohrdanz-jcp-08}
\begin{equation}
\frac{1}{r_{12}}
=
\underbrace{\frac{\operatorname{erfc}(\omega r_{12})}{r_{12}}}_{\mathrm{SR}}
+
\underbrace{\frac{\operatorname{erf}(\omega r_{12})}{r_{12}}}_{\mathrm{LR}},
\end{equation}
Here, \(r_{12}\) is the interelectronic distance and \(\omega\) controls the separation between the two ranges. 
This decomposition of the Coulomb kernel can be generalized
by introducing the parameters $\alpha$ and $\beta$, which
allow independent weighting of exact and approximate DFT
exchange at short and long ranges.\cite{yanai-cpl-04}
 The resulting partition of the Coulomb kernel is
\begin{equation}
\begin{aligned}
\frac{1}{r_{12}}
={}&
\underbrace{
\frac{\alpha\,\operatorname{erfc}(\omega r_{12})
+(\alpha+\beta)\operatorname{erf}(\omega r_{12})}{r_{12}}
}_{\text{Exact exchange}}\\
&+
\underbrace{
\frac{(1-\alpha)\operatorname{erfc}(\omega r_{12})
+(1-\alpha-\beta)\operatorname{erf}(\omega r_{12})}{r_{12}}
}_{\text{DFT exchange}}.
\end{aligned}
\end{equation}

Applying this partition within the generalized Kohn--Sham (GKS) framework gives the exchange energy\cite{yanai-cpl-04}
\begin{equation}
\begin{aligned}
E_x^{\mathrm{GKS}}
={}&
\alpha E_{\mathrm{Fx}}^{\mathrm{SR}}
+(1-\alpha)E_{\mathrm{DFTx}}^{\mathrm{SR}}\\
&+(\alpha+\beta)E_{\mathrm{Fx}}^{\mathrm{LR}}
+(1-\alpha-\beta)E_{\mathrm{DFTx}}^{\mathrm{LR}},
\end{aligned}
\end{equation}
where \(E^{\rm SR/LR}_{\mathrm{Fx}}\) and \(E^{\rm SR/LR}_{\mathrm{DFTx}}\) denote the short- and long-range exact (Fock) and approximate DFT exchange contributions, respectively. 
Here, $\alpha$ and $\alpha+\beta$ specify the weights of
exact exchange in the short- and long-range limits,
respectively.
Conventional long-range corrected RSH functionals employ
$\alpha+\beta=1$, recovering full exact exchange in the
long-range limit.\cite{iikura-jcp-01, rohrdanz-jcp-08}

The range-separation parameter $\omega$ can be determined nonempirically through optimal tuning (OT).\cite{baer-prl-05,stein-prl-10,kronik-jctc-12,fabrizio-jcp-20} 
In conventional OT implementations, the short-range exact-exchange weight $\alpha$ is selected first. The range-separation parameter $\omega$ is then optimized with $\alpha$ held fixed to best align the highest occupied molecular orbital (HOMO) energies of the neutral and anionic systems with the negative IP and EA of the neutral system, respectively:
\begin{equation}
\begin{aligned}
\varepsilon_{\mathrm{HOMO}}(N)&=-IP(N),\\
\varepsilon_{\mathrm{HOMO}}(N+1)&=-EA(N),
\end{aligned}
\end{equation}
where $N$ is the number of electrons in the neutral system. Deviations from the desired orbital-energy alignment are quantified by the tuning error\cite{stein-prl-10,kronik-jctc-12,ohad-prl-26}
\begin{equation}
J^2 = [\varepsilon_{\rm HOMO}(N)+{\rm IP}(N)]^2
+ [\varepsilon_{\rm HOMO}(N+1)+{\rm EA}(N)]^2.
\label{eqn:j2}
\end{equation}
The optimal value of $\omega$ is obtained by minimizing $J^2$.

The relationship between frontier-orbital alignment and PWL provides a physical basis for the OT procedure.\cite{perdew-prl-82,stein-prl-10,stein-jpcl-12,kraisler-prl-13} As illustrated in Figure~\ref{sifig:gas_pwl} of the SI, optimally tuned RSH yields near-piecewise-linear behavior in the gas phase, in contrast to the concave and convex curvature exhibited by HF and PBE, respectively. 
The interplay between the short-range exact-exchange weight $\alpha$ and the range-separation parameter $\omega$ has been investigated in the context of optimal tuning.\cite{refaely-prl-12,joo-jctc-18,bhandari-jctc-19,wing-pnas-21,ren-jctc-25} PWL has also been employed as a criterion for selecting the exact-exchange weight in hybrid functionals.\cite{yang-jpcl-22}

To extend the RSH formalism to dielectric environments, dielectric-screened RSH (SRSH) functionals employ a long-range exact-exchange weight of $\alpha+\beta=1/\varepsilon$, where $\varepsilon$ is the dielectric constant of the surrounding environment.\cite{refaely-prb-11,skone-prb-14,skone-prb-16,kronik-am-18} This incorporates dielectric screening into long-range exchange while allowing independent control of the short-range exact-exchange weight $\alpha$. In the SRSH--PCM framework, the SRSH functional is combined with a polarizable continuum model (PCM) to describe the environmental polarization response.\cite{tomasi-cr-05,herbert-wires-21} This consistent treatment of dielectric screening and environmental polarization has been shown to improve the correspondence between frontier-orbital energies and electron removal and addition energies.\cite{bhandari-jctc-18,joo-jctc-18,bhandari-jctc-19,begam-jctc-20,khatri-jcp-23} The improved frontier-orbital alignment is accompanied by reduced deviations from PWL. As shown in Figure~\ref{sifig:pcm_pwl} of the SI, RSH--PCM exhibits appreciable deviations from PWL, whereas SRSH--PCM largely recovers the near-piecewise-linear behavior obtained with optimally tuned RSH in the gas phase.

Optimal tuning of conventional RSH functionals in dielectric environments is known to suffer from collapse of the range-separation parameter $\omega$.\cite{deQueiroz-jcp-14,sun-jctc-16,bhandari-jctc-18} The SRSH--PCM framework provides a means of circumventing this difficulty by reducing the need to retune $\omega$ in dielectric environments.\cite{bhandari-jctc-18} Yet the physical principles governing the OT outcomes in SRSH--PCM and their relationship to PWL remain unclear. Here, we investigate SRSH--PCM optimal tuning as a function of $\alpha$ and $\varepsilon$, establishing a phase diagram that delineates the finite optimal-tuning, collapse, and previously unreported blow-up regimes. The phase diagram identifies a critical short-range exact-exchange weight $\alpha_c$ that defines the boundaries between these regimes. 
Three independent criteria---minimization of the frontier-orbital alignment error in the global-hybrid limit, minimization of the SRSH--PCM tuning error, and recovery of PWL---identify the same value of $\alpha_c$, establishing the physical significance of this critical weight.

% This can end up in the SI:
All calculations were performed using Q-Chem 6.3.\cite{epifanovsky-jcp-21} The molecular geometries of naphthalene, anthracene, and tetracene were optimized in the gas phase at the $\omega$B97X-D/cc-pVDZ level of theory and used throughout this study. Optimal-tuning and fractional-electron-number calculations were performed using the 6-311+G(d) basis set. Optimized geometries and representative Q-Chem input files are provided in the SI (Sections~\ref{sisec:xyz} and \ref{sisec:input}).

%%%% END Fig1-v8 %%%%

%%%% BEGIN Fig2-v8 %%%%

\begin{figure*}
    \centering
    \includegraphics[width=1.0\linewidth]{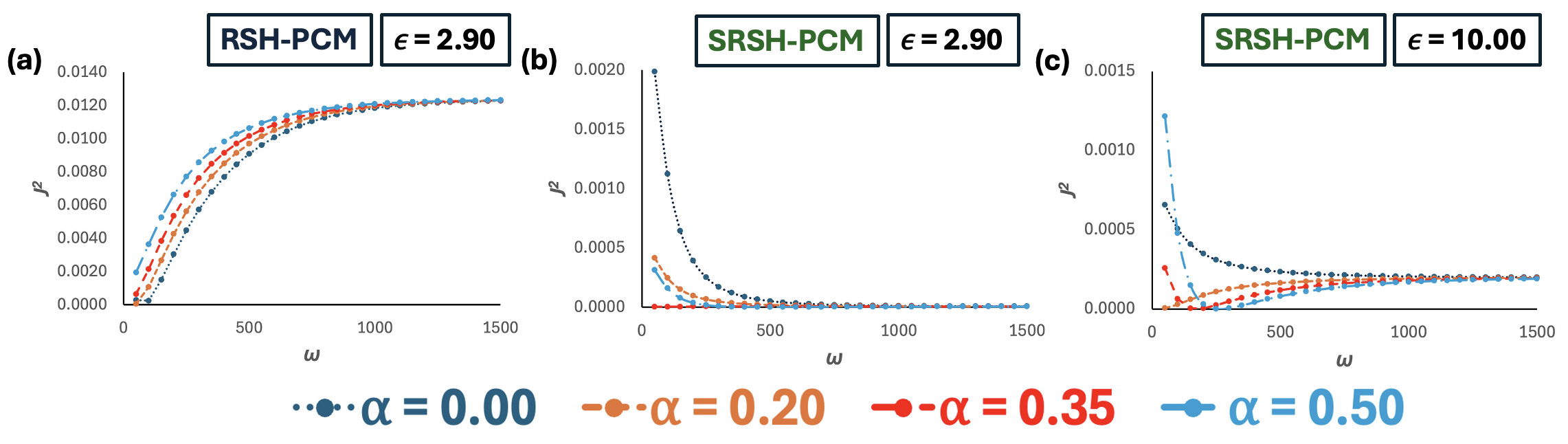}
    \caption{
    Optimal-tuning outcomes in dielectric environments and their dependence on the short-range exact-exchange weight ($\alpha$). (a) RSH--PCM exhibits collapse of the range-separation parameter toward $\omega\to0$ at $\varepsilon=2.90$. (b) SRSH--PCM exhibits blow-up toward $\omega\to\infty$ at the same dielectric constant. (c) At $\varepsilon=10$, SRSH--PCM exhibits blow-up at the lowest considered value ($\alpha=0.0$), collapse at the intermediate value ($\alpha=0.20$), and finite optimal tuning at the higher values ($\alpha=0.35$ and $0.50$).
    }
    \label{fig:tuning}
\end{figure*}

Optimal tuning of conventional RSH--PCM without long-range exchange screening can lead to collapse of the range-separation parameter $\omega$,\cite{sun-jctc-16,bhandari-jctc-18} as illustrated in Figure~\ref{fig:tuning}(a). Although SRSH--PCM can mitigate this tendency toward collapse,\cite{bhandari-jctc-18} we show below that its optimal tuning can still result in collapse and, in some cases, blow-up of $\omega$, as illustrated in Figure~\ref{fig:tuning}(b). To our knowledge, such a blow-up outcome has not previously been reported.

Remarkably, all three outcomes---collapse, blow-up, and a finite optimum---can occur within SRSH--PCM at the same dielectric constant, as illustrated in Figure~\ref{fig:tuning}(c) for $\varepsilon=10$. Blow-up occurs at $\alpha=0$, collapse at $\alpha=0.20$, and finite optimal values of $\omega$ are obtained at $\alpha=0.35$ and $0.50$. 
These results establish that the existence of a finite optimal $\omega$ depends on the interplay between the short-range exact-exchange weight and dielectric screening. 

\begin{figure*}[htbp]
    \centering
   \includegraphics[width=1.0\linewidth]{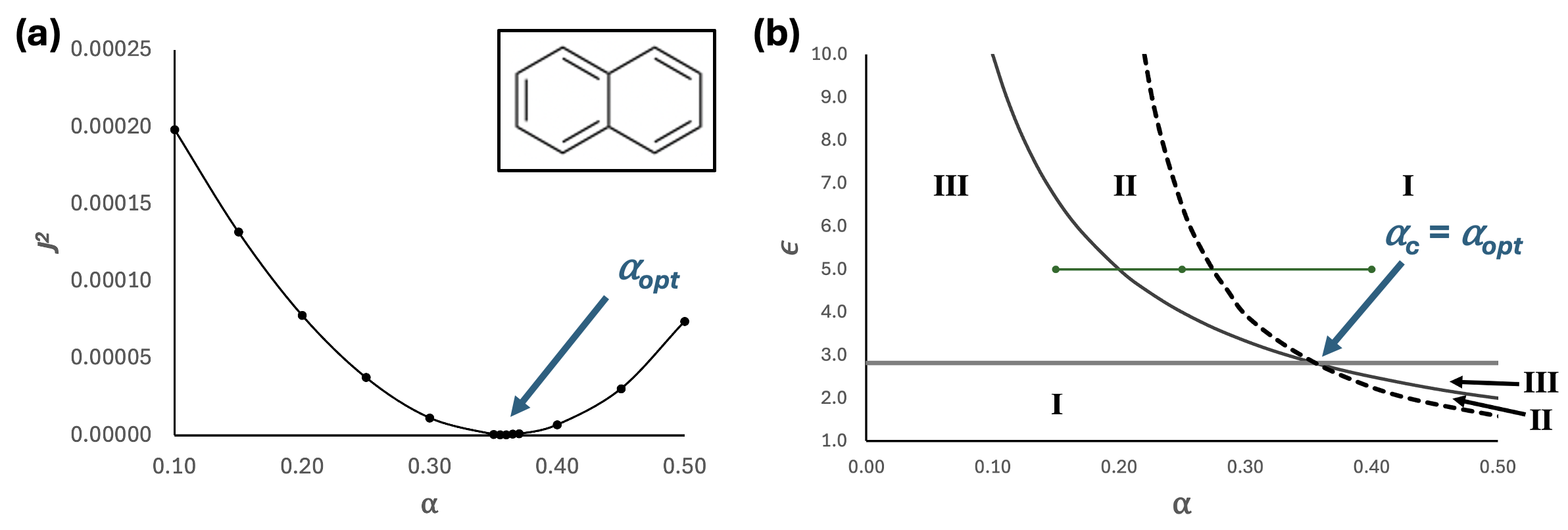}
    \caption{
(a) Dependence of the tuning error $J^2$ on $\alpha$ along $\alpha=1/\varepsilon$, where SRSH--PCM reduces to a global hybrid independent of $\omega$. The minimum identifies the optimal exact-exchange weight $\alpha_{\mathrm{opt}}=0.355$.
(b) Phase diagram of optimal-tuning outcomes for SRSH--PCM in the $(\alpha,\varepsilon)$ parameter space for naphthalene using the 6-311+G(d) basis set. Region I denotes a finite optimal $\omega$, region II denotes collapse toward $\omega\to0$, and region III denotes blow-up toward $\omega\to\infty$. The solid black curve follows the exact relation $\alpha=1/\varepsilon$, separating the collapse and blow-up regimes. The dashed curve marks the boundary between regions I and II. The horizontal gray line marks the boundary between regions I and III and identifies the critical dielectric constant $\varepsilon_c$, at which the ordering of the tuning regimes reverses. Its intersection with the solid curve defines the critical short-range exact-exchange weight $\alpha_c=1/\varepsilon_c$, which agrees with $\alpha_{\mathrm{opt}}$ identified in (a). At $\alpha_c$, finite optimal tuning occurs across the considered dielectric constants. 
The green line illustrates the sequence of transitions from region III through region II to region I as $\alpha$ increases at fixed $\varepsilon=5.0>\varepsilon_c$, with representative points along this scan examined below in Figure~\ref{fig:tuning_cases}.
    }
    \label{fig:phase_diagram}
\end{figure*}

To understand these outcomes, we first note that both collapse
($\omega\to 0$) and blow-up ($\omega\to\infty$) lead to
global-hybrid functionals, with exact-exchange weights of
$\alpha$ and $1/\varepsilon$, respectively.
These two limits become equivalent when $\alpha=1/\varepsilon$,
for which $\beta=0$ and the short- and long-range exact-exchange
weights are identical.
In this case, the exchange functional reduces to that of a
global hybrid,
\begin{equation}
E_x^{\mathrm{GKS}}=\alpha E_{\mathrm{Fx}}+(1-\alpha)E_{\mathrm{DFTx}},
\label{eq:global_hybrid}
\end{equation}
which is independent of $\omega$.  
The dependence of the tuning error on the exact-exchange weight along this global-hybrid curve is shown for naphthalene in Figure~\ref{fig:phase_diagram}(a), revealing a clear minimum in $J^2$ at $\alpha_{\mathrm{opt}}\approx0.355$.
%which is independent of $\omega$. Along this global-hybrid curve, we can characterize the dependence of the tuning error on the exact-exchange weight. For naphthalene, the tuning error $J^2$ exhibits a clear minimum at $\alpha_{\mathrm{opt}}\approx0.355$, as shown in Figure~\ref{fig:phase_diagram}(a).

%bdd
Having identified the optimal exact-exchange weight in the global-hybrid limit, we next investigate its relationship to the optimal-tuning outcomes of SRSH--PCM across the $(\alpha,\varepsilon)$ parameter space. The resulting phase diagram, shown in Figure~\ref{fig:phase_diagram}(b), reveals three distinct regions: region I, with a finite optimal $\omega$; region II, with collapse toward $\omega\to0$; and region III, with blow-up toward $\omega\to\infty$. Numerically, collapse and blow-up are identified when $\omega<50$ and $\omega>1000$, respectively. Parameter-space scans and representative tuning curves used to construct the phase diagram are provided in Section~\ref{sisec:phase} of the SI (Figures~\ref{sifig:phase_map}--\ref{sifig:a355_scans}).

The boundary between regions II and III follows the exact relation $\alpha=1/\varepsilon$ (solid black curve), along which the exchange functional becomes independent of $\omega$, as discussed above. In contrast, the location of the boundary between regions I and II (dashed curve) depends on the molecular system and the functional.

A third, horizontal boundary separates regions I and III, identifying a critical dielectric constant $\varepsilon_c$. The horizontal nature of this boundary is consistent with the global-hybrid form of the exchange functional in the blow-up limit, for which the exact-exchange weight is $1/\varepsilon$. The intersection of this boundary with the solid curve establishes a critical point $(\alpha_c,\varepsilon_c)$ in the phase diagram, at which all three tuning outcome regions meet. Remarkably, the critical exact-exchange weight $\alpha_c$ agrees, within the numerical resolution of our calculations, with the optimal weight $\alpha_{\mathrm{opt}}$ independently identified from the global-hybrid $J^2$ minimum in Figure~\ref{fig:phase_diagram}(a).

The critical point connects the finite-tuning regions above and below $\varepsilon_c$, where finite optimal tuning occurs at higher and lower values of $\alpha$, respectively. Therefore, $\alpha_c$ identifies the short-range exact-exchange weight at which finite optimal tuning persists across dielectric environments, except at $\varepsilon=\varepsilon_c$, where the functional is independent of $\omega$ and no unique optimal value of $\omega$ is defined. The critical point also marks a reversal in the sequence of tuning regimes encountered as $\alpha$ increases, depending on whether $\varepsilon$ is above or below $\varepsilon_c$.

For $\varepsilon>\varepsilon_c$, increasing $\alpha$ produces transitions from region III (blow-up) through region II (collapse) to region I (finite optimal $\omega$). This sequence can be understood in terms of the relative weights of short- and long-range exact exchange. For $\alpha<1/\varepsilon$, increasing $\omega$ extends the larger long-range exact-exchange weight to shorter interelectronic distances, favoring blow-up (region III). For $\alpha>1/\varepsilon$, decreasing $\omega$ extends the larger short-range exact-exchange weight to longer interelectronic distances, favoring collapse (region II). At still larger $\alpha$, a balance between the short- and long-range exact-exchange contributions can be established, yielding a finite optimal $\omega$ (region I).

For $\varepsilon<\varepsilon_c$, the ordering of the tuning regimes reverses, with the transition from blow-up to collapse again occurring at $\alpha=1/\varepsilon$. For $\alpha>1/\varepsilon$, increasing $\omega$ extends the smaller long-range exact-exchange weight to shorter interelectronic distances, favoring blow-up (region III). For $\alpha<1/\varepsilon$, decreasing $\omega$ extends the smaller short-range exact-exchange weight to longer interelectronic distances, favoring collapse (region II). The balance between short- and long-range exact exchange required for finite optimal tuning is now achieved at lower rather than higher values of $\alpha$.

%%%% END Fig3-v8 %%%%

%%%% BEGIN Fig4-v8 %%%%

The agreement between $\alpha_c$ and $\alpha_{\mathrm{opt}}$
suggests that the structure of the optimal-tuning phase diagram
is closely connected to the physical basis of optimal tuning,
namely the recovery of PWL.
To investigate this connection, we next examine the
piecewise linearity of the total energy in the three tuning
regimes, using the representative points along the green line
at $\varepsilon=5.0$ in Figure~\ref{fig:phase_diagram}(b).
%We next examine the piecewise linearity of the total energy in the three tuning regimes, using the representative points along the green line at $\varepsilon=5.0$ in Figure~\ref{fig:phase_diagram}(b). 
We quantify deviations from PWL by $\Delta E$, defined as the difference between the calculated fractional-electron total energy, $E(N+\delta)$, and the linear interpolation between the integer-electron total energies, $E(N)$ and $E(N+1)$, where $N$ is an integer electron number and $0\leq\delta\leq1$:
\begin{equation}
\Delta E(N+\delta)=E(N+\delta)-[(1-\delta)E(N)+\delta E(N+1)]\approx\sigma\delta(1-\delta).
\label{eqn:pwl}
\end{equation}

Here, $\sigma$ is the fitted curvature parameter. Positive (negative) $\sigma$ indicates concave (convex) behavior, with the fractional-electron energy lying above (below) the straight line connecting the integer-electron energies. The maximum absolute deviation in the quadratic fit occurs at $\delta=1/2$, with a signed value of $\Delta E_{\rm Max}=\sigma/4$. The condition $\sigma=0$ corresponds to PWL within the quadratic approximation.

\begin{figure*}[h!]
    \centering
    \includegraphics[width=1.0\linewidth]{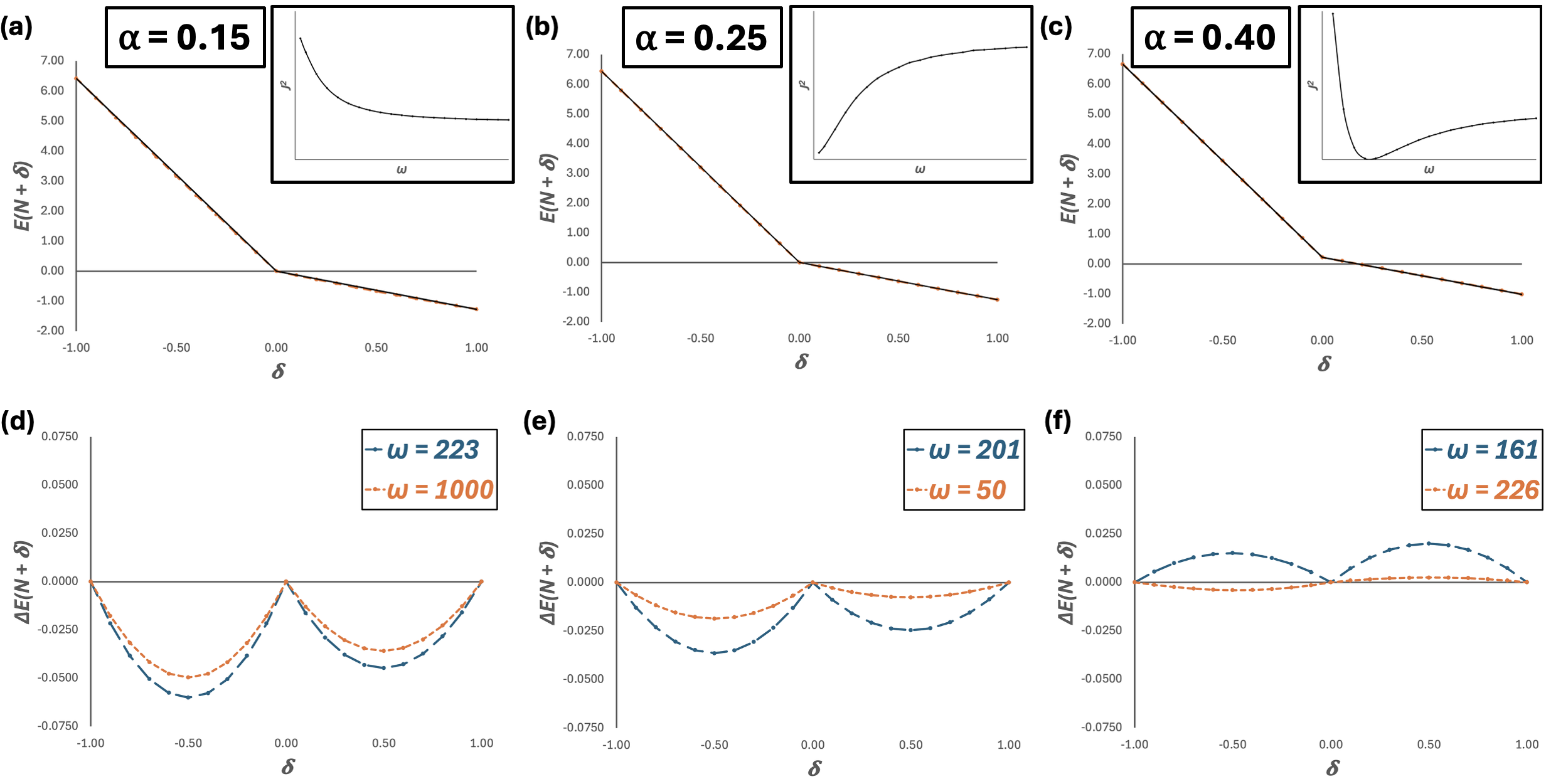}
\caption{
Piecewise linearity (PWL) and its deviations for representative
$\alpha$ values in tuning regions III, II, and I at
$\epsilon=5.0$.
Upper panels (a--c) show the fractional-electron total
energies for the blow-up, collapse, and finite optimal-tuning
cases, respectively, with insets showing the corresponding
optimal-tuning functions.
Lower panels (d--f) resolve the deviations from PWL,
$\Delta E$.
Blue curves correspond to gas-phase-tuned $\omega$,
and orange curves to PCM-retuned $\omega$.
For the blow-up and collapse cases, limiting values
of $\omega=1000$ and $50$, respectively, were used.
}
\label{fig:tuning_cases}
\end{figure*}

We compare the fractional-electron energies and their deviations from PWL obtained using gas-phase-tuned and PCM-retuned values of $\omega$, as shown in Figure~\ref{fig:tuning_cases}. The results correspond to electron addition to and removal from the neutral system with $n_{\rm occ}$ electrons at three values of $\alpha$: $0.15$, $0.25$, and $0.40$, representing the blow-up, collapse, and finite-tuning regions, respectively. For the blow-up and collapse cases, we adopt the numerical cutoffs of $\omega=1000$ and $50$, respectively, used in constructing the phase diagram.

The fractional-electron energy curves in Figure~\ref{fig:tuning_cases}(a--c) appear nearly piecewise linear for all three representative tuning outcomes, even in the two cases of optimal-tuning failure. The insets show the corresponding optimal-tuning functions. The deviations $\Delta E$, shown in Figures~\ref{fig:tuning_cases}(d--f), provide a more sensitive measure of PWL recovery. In all three cases, PCM retuning reduces these deviations relative to the gas-phase-tuned results. The smallest deviations are obtained in the finite-tuning regime, whereas appreciable deviations persist in both the collapse and blow-up regimes at their respective cutoff values of $\omega$. 
These results confirm that finite optimal tuning is accompanied by improved recovery of PWL in dielectric environments.

%%%% END Fig4-v8 %%%%

%%%% BEGIN Fig5-v8 %%%%

\begin{figure*}[h!]
    \centering
    \includegraphics[width=1.0\linewidth]{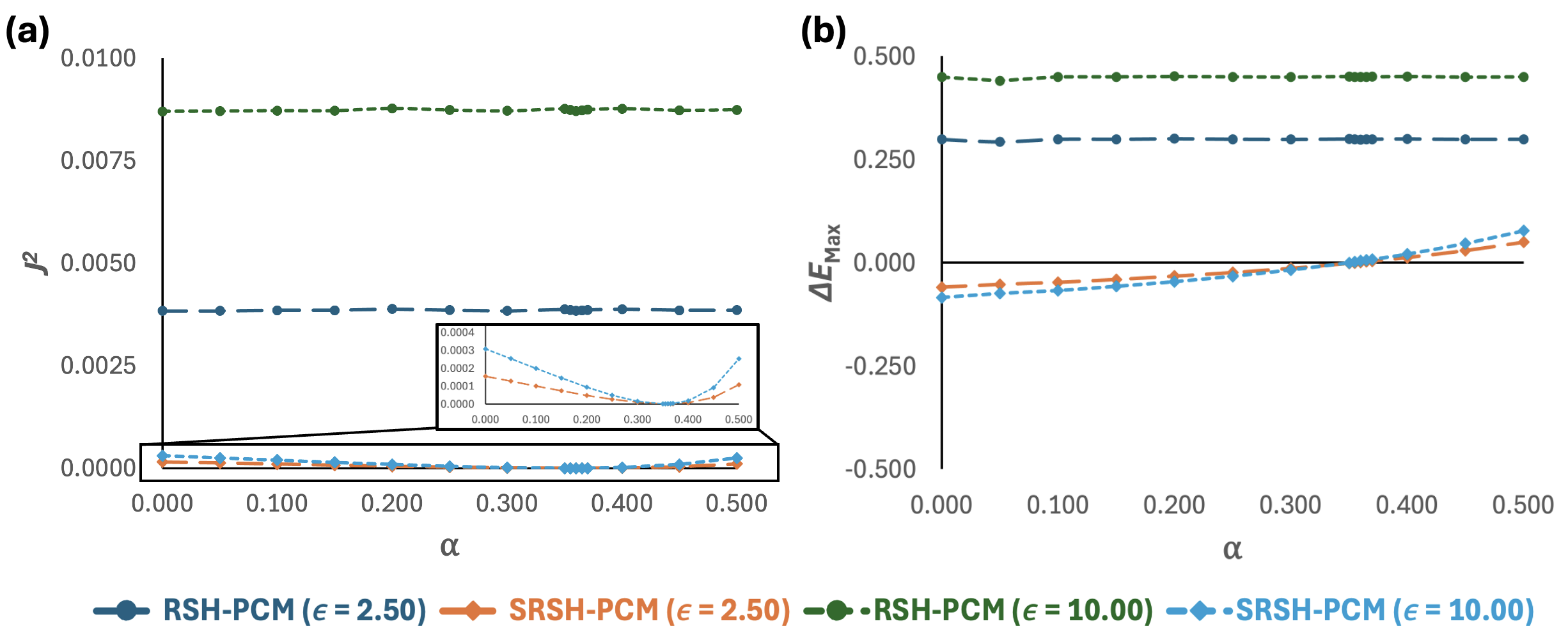}
    \caption{
Dependence of the tuning error and PWL curvature on the short-range exact-exchange weight, $\alpha$, for naphthalene.
(a) Tuning error, $J^2$, for RSH--PCM and SRSH--PCM at dielectric constants $\varepsilon=2.50$ and $10.00$, using the gas-phase optimally tuned value of $\omega$ corresponding to each $\alpha$. The inset resolves the shallow but clear minimum in the SRSH--PCM tuning error.
(b) Signed maximum deviation from PWL, $\Delta E_{\rm Max}=\sigma/4$, obtained from the quadratic fit defined in Eq.~\ref{eqn:pwl}. For SRSH--PCM, the value of $\alpha$ yielding zero curvature agrees with that minimizing $J^2$ for both dielectric constants.
}
    \label{fig:alpha-pwl}
\end{figure*}

Having confirmed the connection between finite optimal tuning and improved recovery of PWL, we next investigate whether the critical short-range exact-exchange weight $\alpha_c$ also promotes recovery of PWL and minimization of the tuning error, $J^2$, without retuning $\omega$ in the dielectric environment. To this end, we systematically vary $\alpha$, using the corresponding gas-phase optimally tuned value of $\omega$ at each point. Across the examined range of $\alpha$, SRSH--PCM yields substantially smaller tuning errors than RSH--PCM at the considered dielectric constants, $\varepsilon=2.50$ and $10.00$, as shown in Figure~\ref{fig:alpha-pwl}(a). This is consistent with previously demonstrated improvements in frontier-orbital alignment with the corresponding IP and EA for SRSH--PCM relative to conventional RSH--PCM, even without retuning $\omega$ in the dielectric environment.\cite{bhandari-jctc-18} Notably, the shallow minima resolved in the inset occur at the same value of $\alpha$ for both dielectric constants, which lie on opposite sides of $\varepsilon_c$.

We now relate the common minimum in the tuning error to recovery of PWL. Figure~\ref{fig:alpha-pwl}(b) shows the dependence on $\alpha$ of the signed deviation $\Delta E_{\rm Max}=\sigma/4$ obtained from the quadratic fit defined in Eq.~\ref{eqn:pwl}. For SRSH--PCM, $\Delta E_{\rm Max}$ vanishes at the same value of $\alpha$ that minimizes the tuning error in Figure~\ref{fig:alpha-pwl}(a) for both dielectric constants. This value agrees with the critical weight $\alpha_c$ identified from the phase diagram and the optimal weight $\alpha_{\mathrm{opt}}$ determined from the global-hybrid $J^2$ minimum.

To examine the generality of these findings, we extend our analysis to anthracene and tetracene. The qualitative form of the optimal-tuning phase diagram obtained for naphthalene is also found for these molecules, with all three tuning outcome regions meeting at a critical point $(\alpha_c,\varepsilon_c)$ for each molecule (see Section~\ref{sisec:molecules} of the SI). The optimal exact-exchange weights for anthracene and tetracene are determined by minimizing the tuning error in the global-hybrid limit of SRSH--PCM (see Figure~\ref{sifig:anthr_tetra_j2_scan}). The resulting optimal weight decreases with increasing molecular size, from $\alpha_{\rm opt}=0.355$ for naphthalene to $0.335$ for anthracene and $0.310$ for tetracene (at a resolution of $0.005$). As in naphthalene, the $\alpha_{\rm opt}$ values identified from the global-hybrid analysis also minimize the SRSH--PCM tuning error at both considered dielectric constants (see Figure~\ref{sifig:anthr_tetra_fig5a}). We are currently investigating the dependence of $\alpha_c$ on molecular properties across different families of molecules.

%%%% END Fig5-v8 %%%%

%%%% BEGIN conclusions-v8 %%%%

We have established three distinct outcomes of optimal tuning in SRSH--PCM: a finite optimal $\omega$, collapse of the range-separation parameter toward $\omega\to0$, and a previously unreported blow-up toward $\omega\to\infty$. Their dependence on the short-range exact-exchange weight $\alpha$ and dielectric constant $\varepsilon$ defines a phase diagram with a critical point $(\alpha_c,\varepsilon_c)$ at which all three tuning regimes meet.

The overall structure of the phase diagram is general, with an exact, system-independent boundary between collapse and blow-up at $\alpha=1/\varepsilon$, along which SRSH--PCM reduces to a global hybrid. The remaining two boundaries depend on the molecular system and the underlying DFT approximation. The critical dielectric constant $\varepsilon_c$ marks a reversal in the ordering of the tuning regimes, and the critical weight $\alpha_c$ identifies a vertical line of finite optimal tuning across dielectric environments, except at the critical point itself.

Remarkably, for naphthalene, four independently determined values of the short-range exact-exchange weight agree: the critical weight $\alpha_c$ identified from the phase diagram, the optimal weight $\alpha_{\mathrm{opt}}$ determined from the global-hybrid $J^2$ minimum, the weight minimizing the SRSH--PCM tuning error, and the weight yielding recovery of PWL ($\sigma=0$). The agreement among these four values establishes a direct connection between frontier-orbital alignment, piecewise linearity, and the boundaries between the different tuning regimes. These findings highlight the central role of PWL in governing optimal-tuning behavior in dielectric environments.

The critical weight $\alpha_c$ is determined by the molecular system and the underlying functional rather than the dielectric environment. Our results for anthracene and tetracene further demonstrate the common qualitative structure of the phase diagrams and the agreement among $\alpha_c$, $\alpha_{\mathrm{opt}}$ determined from the global-hybrid $J^2$ minimum, and the short-range exact-exchange weight minimizing the SRSH--PCM tuning error. The results also reveal a decrease in the optimal exact-exchange weight with increasing molecular size. These findings suggest that minimizing the tuning error in the global-hybrid limit provides a practical route to selecting the short-range exact-exchange weight for SRSH--PCM calculations across a wide range of dielectric environments.

\paragraph{Supporting Information.}

The Supplemental Material contains additional analyses of piecewise linearity in gas-phase and dielectric environments, details of the optimal-tuning phase-diagram construction, and results examining the molecular dependence of the critical short-range exact-exchange fraction. Optimized molecular geometries and representative Q-Chem input files are also provided.

\paragraph{Acknowledgments} The authors are grateful for the generous resource allocations provided by the Kent State University, College of Arts and Sciences Computing Cluster. This material is based upon work supported by the U.S. Department of Energy, Office of Science, Office of Basic Energy Sciences under Award No. DESC0025404

\providecommand{\latin}[1]{#1}
\makeatletter
\providecommand{\doi}
  {\begingroup\let\do\@makeother\dospecials
  \catcode`\{=1 \catcode`\}=2 \doi@aux}
\providecommand{\doi@aux}[1]{\endgroup\texttt{#1}}
\makeatother
\providecommand*\mcitethebibliography{\thebibliography}
\csname @ifundefined\endcsname{endmcitethebibliography}
  {\let\endmcitethebibliography\endthebibliography}{}

\end{document}

%\section{Computational Methods}

%The geometries of the examined molecules (naphthalene, benzene, and anthracene) were optimized at the $\omega$B97X-D/cc-pVDZ level of theory. The optimized coordinates are given in Table \ref{sitab:nap_coords}. All calculations were carried out with the Q-Chem 6.3 software package. Sample inputs are provided in SI Section .
\part{Supporting Results}
\section{Piecewise Linearity}% in Gas-Phase and Dielectric Environments}
\label{sisec:pwl}

\begin{figure*}
    \centering
    \includegraphics[width=1.0\linewidth]{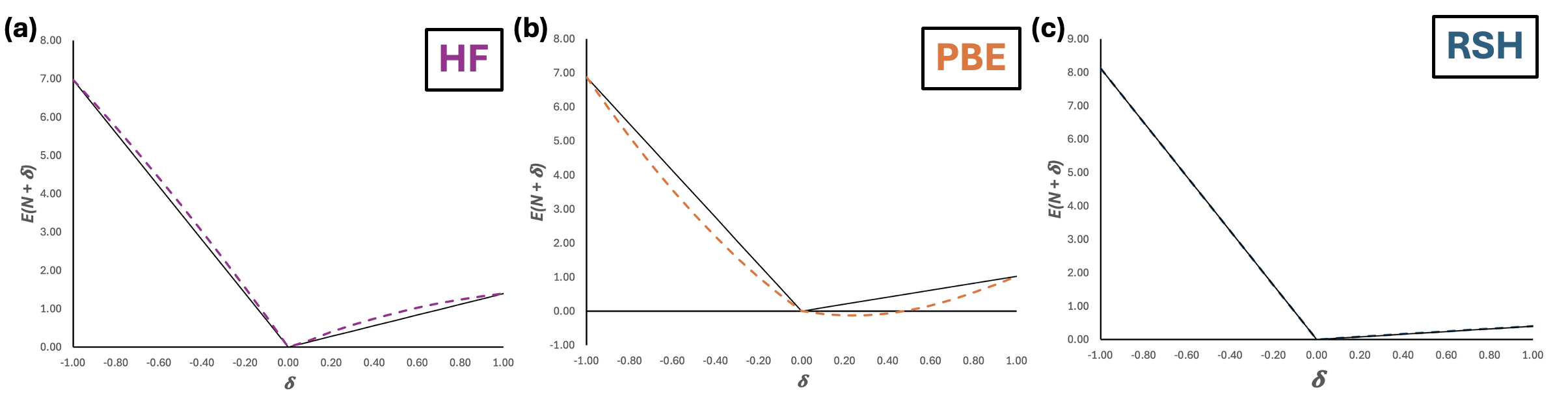} 
\caption{
Fractional-electron total energies illustrating
deviations from piecewise linearity for gas-phase
HF, PBE, and RSH ($\alpha=0.20$) calculations.
%\textcolor{red}{XXX remove repeated pwl fit}
}
    \label{sifig:gas_pwl}
\end{figure*}

\begin{figure*}
    \centering
    \includegraphics[width=1.0\linewidth]{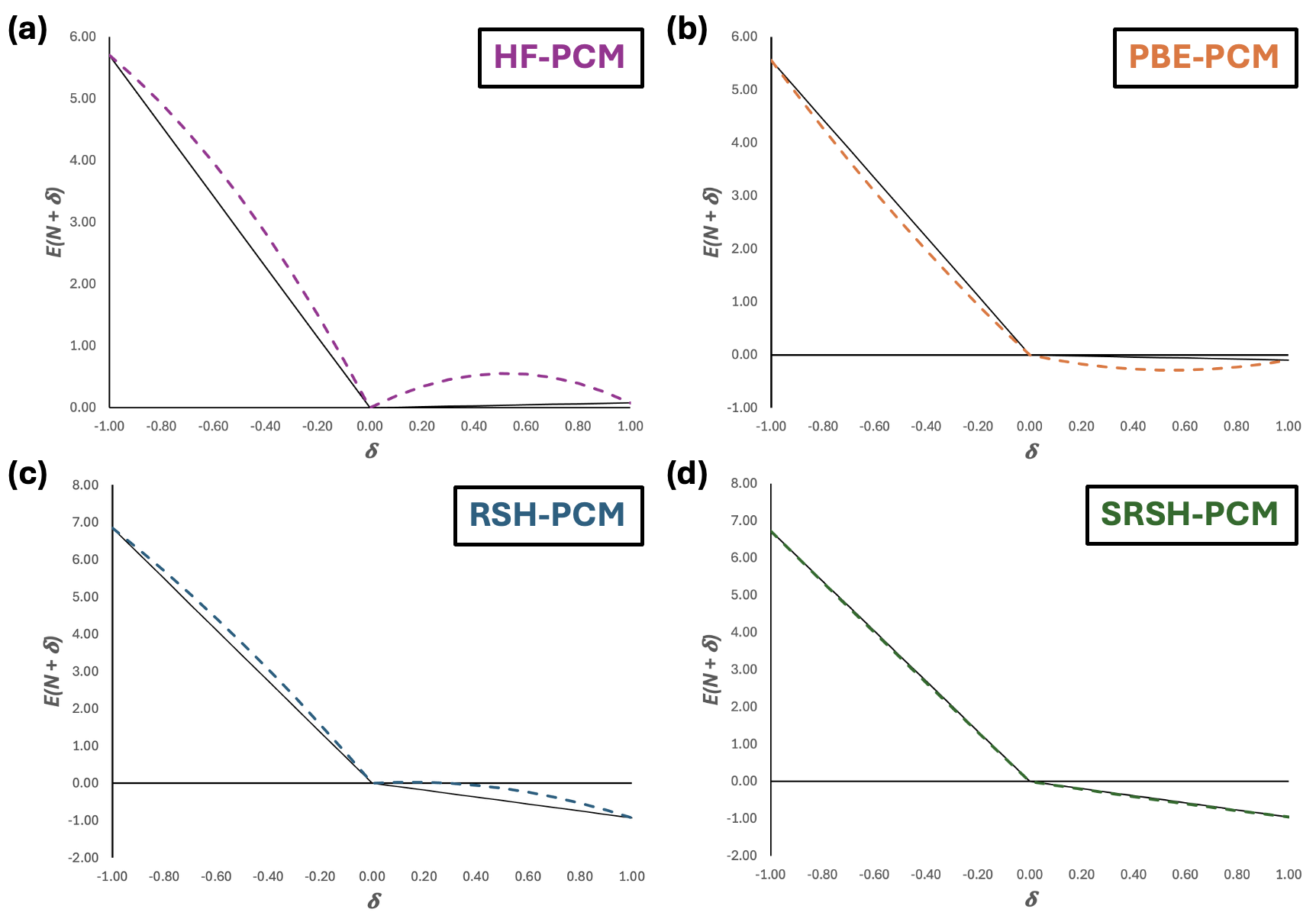}
    \caption{Constructed $E(N + \delta)$ graphs for PWL assessment of condensed-phase results for (a) HF-PCM, (b) PBE-PCM, (c) RSH-PCM, and (d) SRSH-PCM. Both RSH-PCM and SRSH-PCM utilized $\alpha=0.20$, and PCM ($\epsilon=2.90$) was applied in all cases. 
    %\textcolor{red}{XXX clean box just the level HF-PCM , etc Make the size and text  of the axis caption the same -- compare/consistent to Figure S1 }
    }
    \label{sifig:pcm_pwl}
\end{figure*}

Figure \ref{sifig:gas_pwl} illustrates the characteristic concave and
convex deviations from PWL obtained with HF and PBE,
respectively, and the near-piecewise-linear behavior
obtained with optimally tuned RSH in the gas phase.
Figure  \ref{sifig:pcm_pwl} illustrates how environmental polarization
modifies these trends. In particular, dielectric
screening of long-range exchange in SRSH--PCM
substantially reduces the deviations from PWL
observed with conventional RSH--PCM.

\clearpage
\section{Phase Diagram Construction}
\label{sisec:phase}

The optimal-tuning phase diagram of naphthalene
was constructed by sampling the $(\alpha,\epsilon)$
parameter space over the ranges
$0.00\leq\alpha\leq0.50$ and
$1.25\leq\epsilon\leq10.00$.
Initial scans employed increments of
$\Delta\alpha=0.05$ and $\Delta\epsilon=0.5$.
Near the boundaries between tuning regimes,
the sampling was refined to increments as small as
$\Delta\alpha=0.002$ and $\Delta\epsilon=0.01$.

%The optimal-tuning phase diagram of naphthalene was constructed by considering pairs of $(\alpha, \epsilon)$ within the ranges of $\alpha=0.00-0.50$ and $\epsilon=1.25-10.00$. Original coarse scans were conducted every 0.05 increment of $\alpha$ at $\epsilon$ increments of 0.5. At transition boundaries, the resolution was increased up to 0.002 $\alpha$ and 0.01 $\epsilon$ increments. 

\begin{figure*}
    \centering
    \includegraphics[width=0.9\linewidth]{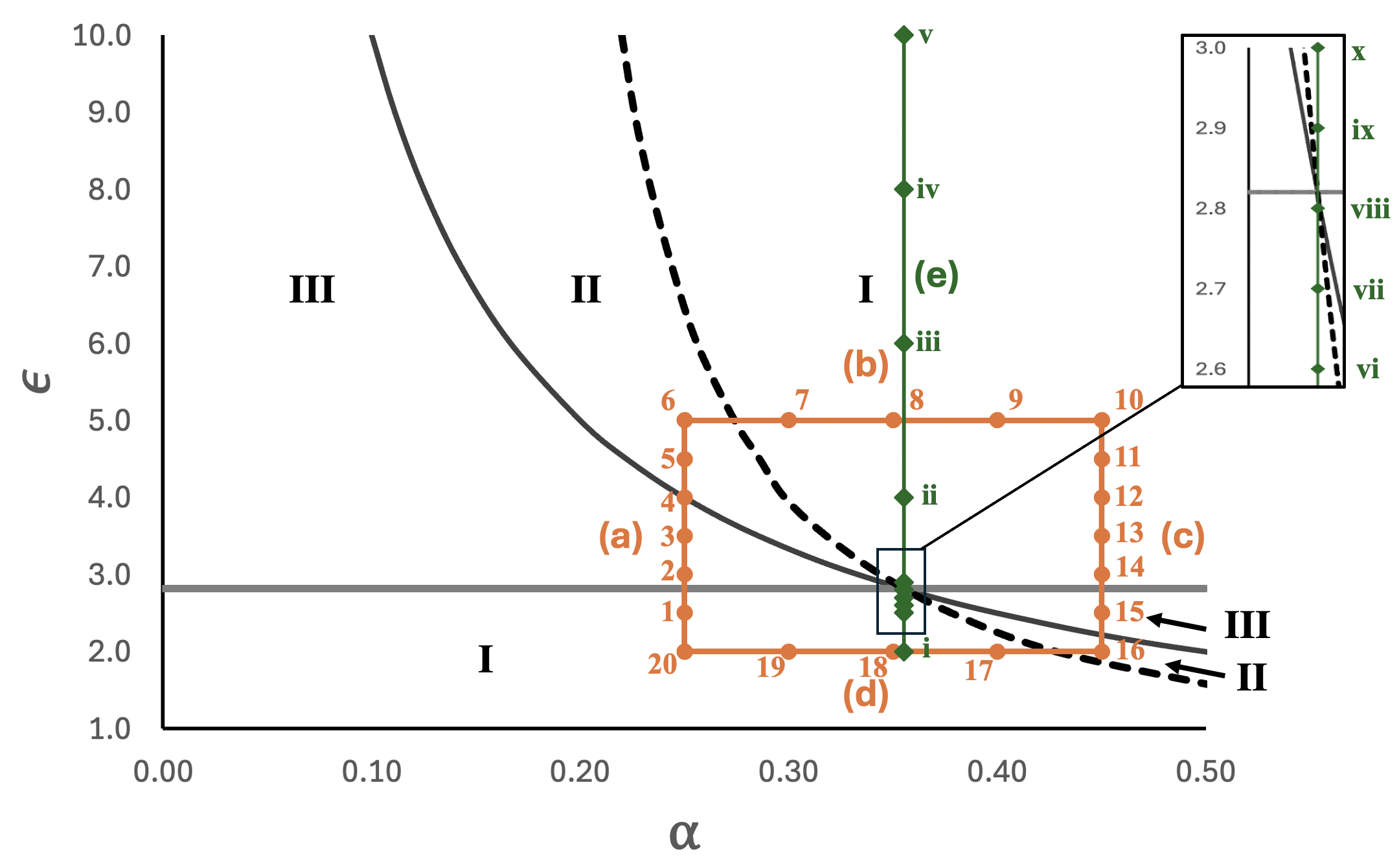}
    \caption{
Phase diagram mapping selected scans along
fixed $\alpha$ and $\epsilon$ values (orange) and
along $\alpha_{\rm opt}=0.355$ (green).
The individual points are labeled to identify the
corresponding tuning functions presented in the
following figures.
    }
    \label{sifig:phase_map}
\end{figure*}

Here, we provide the tuning functions along selected
lines in the $(\alpha,\epsilon)$ parameter space,
highlighted in the phase diagram in
Figure~\ref{sifig:phase_map}, confirming the designated
tuning outcomes in the different regimes.
Scans at fixed $\alpha$ and $\epsilon$ values are
indicated in orange.
An additional scan along the $\alpha_{\rm opt}=0.355$
line, indicated in green, examines the persistence of
finite optimal tuning across a broad range of dielectric
constants.

%To demonstrate the robustness of the phase transition diagram, scans along particular $\alpha$ and $\epsilon$ values were conducted. Figure \ref{sifig:phase_map} displays the performed scans at fixed $\alpha$ and $\epsilon$ values in orange. Additionally, a scan along the $\alpha_{\rm opt}=0.355$ line were additionally conducted to confirm convergence across dielectrics.

\begin{figure}
    \centering
    \includegraphics[width=0.95\linewidth]{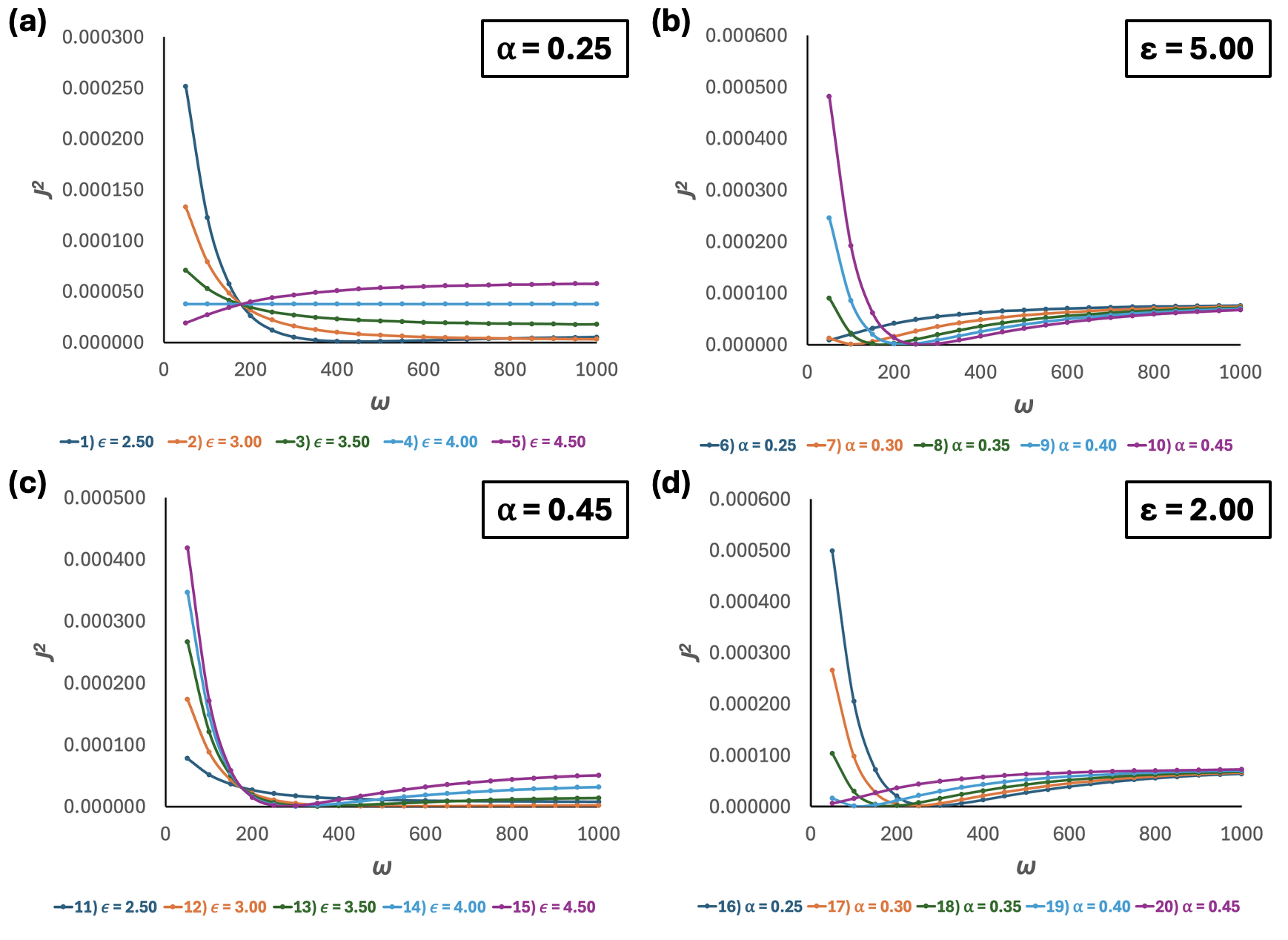}
    \caption{
Tuning functions corresponding to the selected scans
highlighted in Figure~\ref{sifig:phase_map}.
Panels (a) and (c) present scans at fixed
$\alpha=0.25$ and $\alpha=0.45$, respectively.
Panels (b) and (d) present scans at fixed
$\epsilon=5.00$ and $\epsilon=2.00$, respectively.
The labels of the individual tuning curves correspond
to the labeled points in the phase diagram.
}
\end{figure}
\begin{figure}
    \centering
    \includegraphics[width=0.8\linewidth]{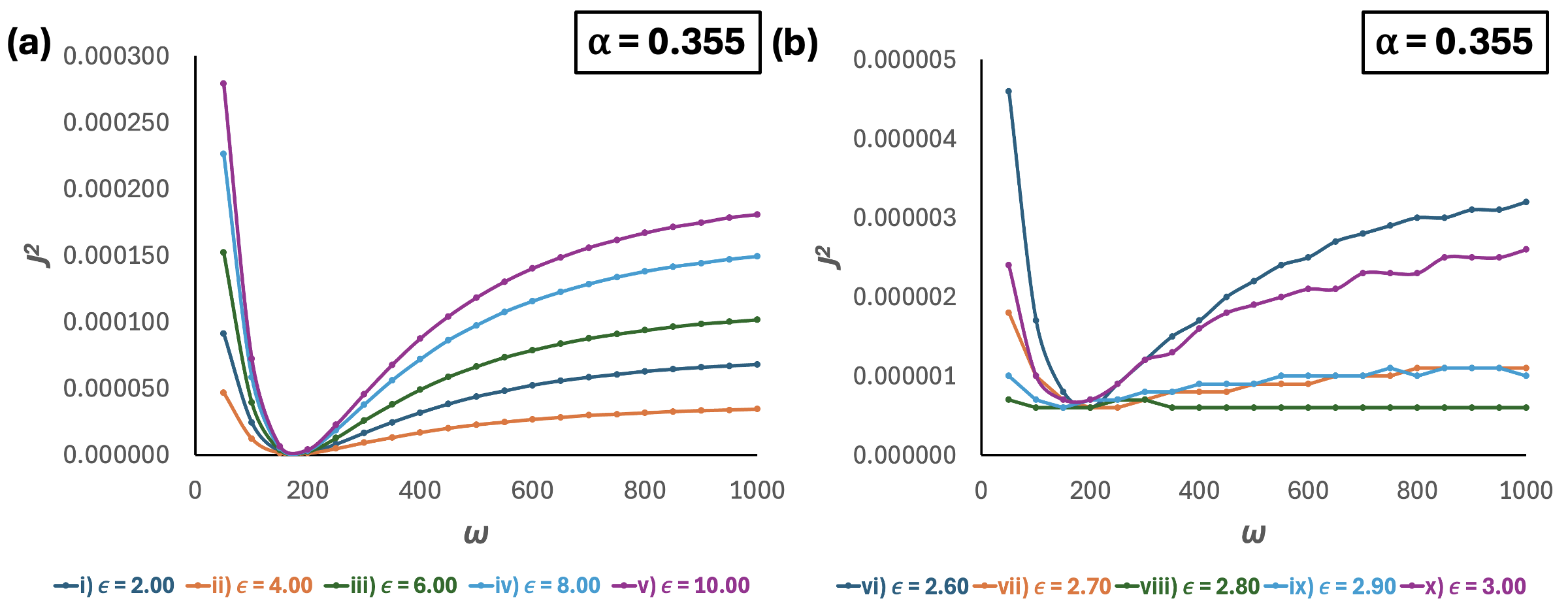}
\caption{
Tuning functions along the $\alpha_{\rm opt}=0.355$
line highlighted in green in Figure~\ref{sifig:phase_map}.
(a) Results for $\epsilon=2.00$, 4.00, 6.00, 8.00,
and 10.00.
(b) Results near the critical dielectric constant,
$\epsilon_c$, for $\epsilon=2.60$, 2.70, 2.80,
2.90, and 3.00.
At $\epsilon=2.80$, the condition
$\epsilon\approx 1/\alpha_{\rm opt}$ results in a
nearly flat tuning function.
The minimum becomes more pronounced as $\epsilon$
deviates further from $\epsilon_c$.
The labels of the individual tuning curves correspond
to the labeled points in the phase diagram.
}    
    \label{sifig:a355_scans}
\end{figure}

\clearpage

\section{Molecular Dependence of critical $\alpha$ }
\label{sisec:molecules}

\begin{figure*}
    \centering
    \includegraphics[width=0.8\linewidth]{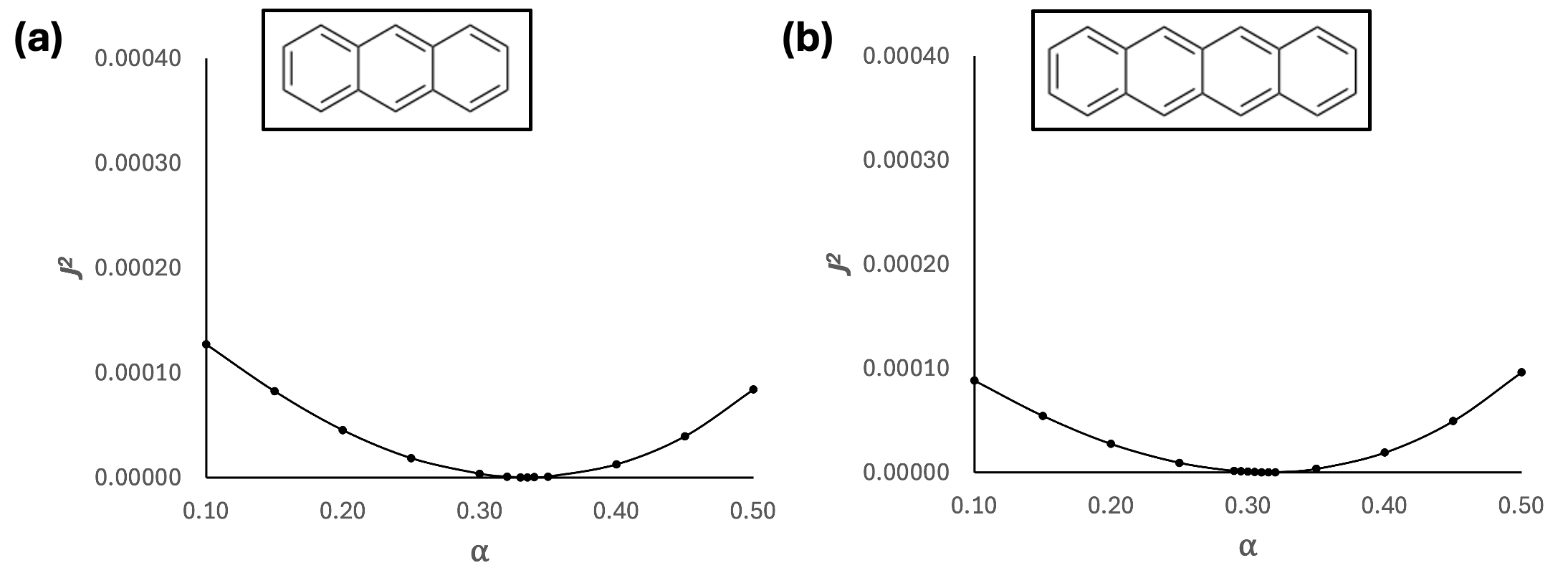}
    \caption{
Dependence of the tuning error, $J^2$, on the
short-range exact-exchange fraction, $\alpha$, for
the global-hybrid subgroup of SRSH--PCM functionals
for anthracene and tetracene.
The optimal values decrease with increasing molecular size: 0.355, 0.335 and 0.310 for  naphthalene, anthracene, and tetracene, respectively.
}
    \label{sifig:anthr_tetra_j2_scan}
\end{figure*}

\begin{figure*}
    \centering
    \includegraphics[width=0.8\linewidth]{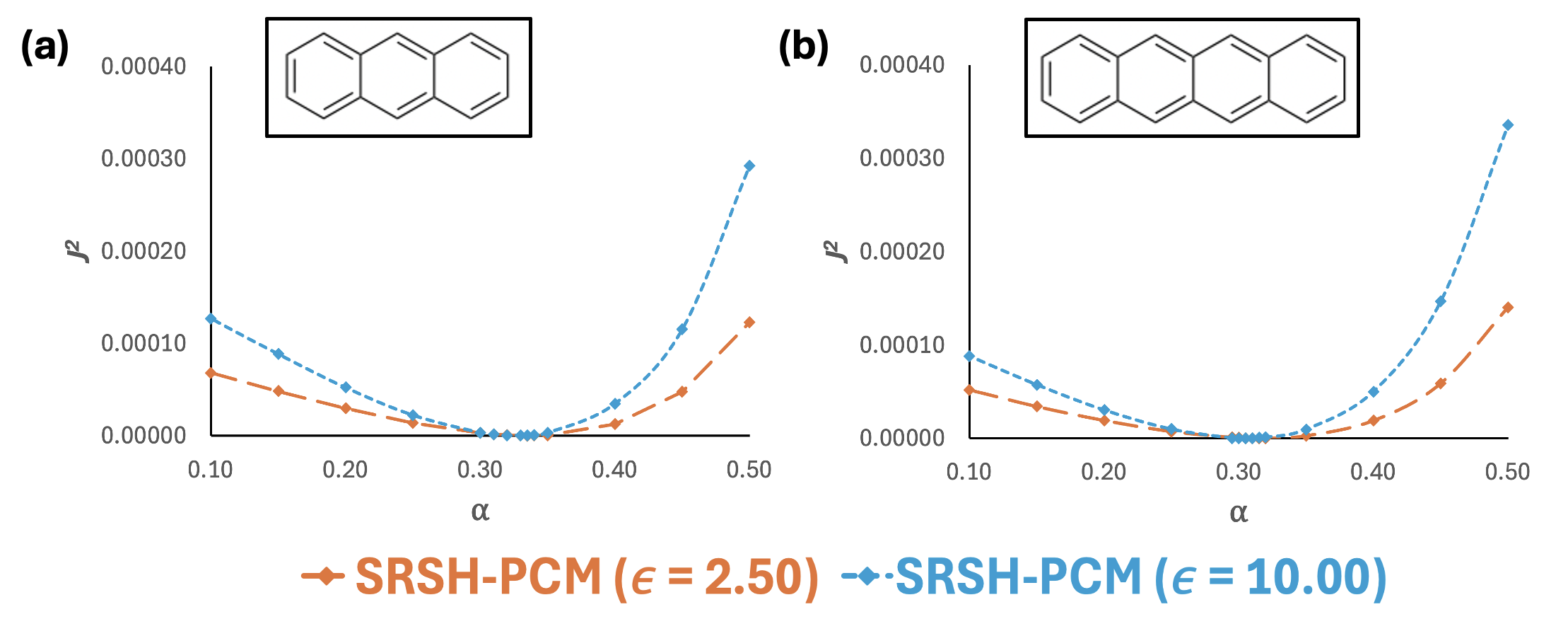}
    \caption{
Dependence of the SRSH--PCM tuning error, $J^2$,
on the short-range exact-exchange fraction, $\alpha$,
for (a) anthracene and (b) tetracene at dielectric
constants $\epsilon=2.50$ and $10.00$.
For each molecule, the minima occur at approximately
the same $\alpha_{\rm opt}$ identified from the
global-hybrid analysis in SI Figure~\ref{sifig:anthr_tetra_j2_scan}.  
    }
    \label{sifig:anthr_tetra_fig5a}
\end{figure*}

\clearpage

\part{Computational Setup}
\section{Molecular Coordinates}

\begin{table}[]
    \centering
    \begin{tabular}{c r r r}
Atom & \multicolumn{1}{c}{X} & \multicolumn{1}{c}{Y} & \multicolumn{1}{c}{Z} \\
\hline
C & 2.4299822627880700 & -0.7085677652421800 & 0.0000000000000049 \\
C & 2.4299822627421100 & 0.7085677623000230 & -0.0000000000000067 \\
C & 1.2442942623558100 & 1.4003912888963000 & -0.0000000000000032 \\
C & 0.0000000003459797 & 0.7122626419937270 & 0.0000000000000039 \\
C & 0.0000000009312307 & -0.7122626388879210 & 0.0000000000000055 \\
C & 1.2442942618141200 & -1.4003912889044000 & 0.0000000000000127 \\
C & -1.2442942587967900 & -1.4003912884819800 & -0.0000000000000045 \\
C & -2.4299822614315400 & -0.7085677630428770 & -0.0000000000000060 \\
C & -2.4299822620429500 & 0.7085677635755020 & 0.0000000000000049 \\
C & -1.2442942607287300 & 1.4003912905924400 & 0.0000000000000076 \\
H & 3.3785953806660500 & -1.2483551780227800 & 0.0000000000000051 \\
H & 3.3785953811739200 & 1.2483551737101400 & -0.0000000000000177 \\
H & 1.2413982331216600 & 2.4929831820028100 & -0.0000000000000094 \\
H & 1.2413982283483200 & -2.4929831813266500 & 0.0000000000000224 \\
H & -1.2413982408551400 & -2.4929831822192400 & -0.0000000000000126 \\
H & -3.3785953742267300 & -1.2483551840357400 & -0.0000000000000148 \\
H & -3.3785953754049900 & 1.2483551840036900 & 0.0000000000000070 \\
H & -1.2413982410240300 & 2.4929831838824500 & 0.0000000000000096 \\
\hline
\hline
    \end{tabular}
    \caption{Optimized molecular geometry of naphthalene.}
    \label{sitab:nap_coords}
\end{table}

\begin{table}[]
    \centering
    \begin{tabular}{c r r r}
Atom & \multicolumn{1}{c}{X} & \multicolumn{1}{c}{Y} & \multicolumn{1}{c}{Z} \\
\hline
C & 3.6545127405849000 & -0.7140920643809250 & 0.0000000000000000 \\
C & 3.6545159173250600 & 0.7140973760486220 & 0.0000000000000000 \\
C & 2.4777146401208300 & 1.4056120123387100 & 0.0000000000000000 \\
C & 1.2205845376324600 & 0.7182110783204640 & 0.0000000000000000 \\
C & 2.4777086576133200 & -1.4056019416889800 & 0.0000000000000000 \\
C & 1.2205812109027100 & -0.7181953216721130 & 0.0000000000000000 \\
C & -0.0000023177150066 & 1.4005686365767900 & 0.0000000000000000 \\
C & -1.2205964843387100 & 0.7182150855696680 & 0.0000000000000000 \\
C & -0.0000083176418204 & -1.4005476257784700 & 0.0000000000000000 \\
C & -1.2205999254594500 & -0.7181889251897180 & 0.0000000000000000 \\
C & -2.4777197963392800 & 1.4056213865518300 & 0.0000000000000000 \\
C & -3.6545269505974800 & 0.7141114044474930 & 0.0000000000000000 \\
C & -3.6545302373431000 & -0.7140744504042660 & 0.0000000000000000 \\
C & -2.4777261065892700 & -1.4055896736167700 & 0.0000000000000000 \\
H & 4.6051887323619300 & -1.2501124472721900 & 0.0000000000000000 \\
H & 4.6051949578453200 & 1.2501121863007900 & 0.0000000000000000 \\
H & 2.4751767642881900 & 2.4980309879466600 & 0.0000000000000000 \\
H & 2.4751650800398400 & -2.4980208743048600 & 0.0000000000000000 \\
H & -0.0000020945185320 & 2.4939472278006200 & 0.0000000000000000 \\
H & -0.0000133750552837 & -2.4939262462960600 & 0.0000000000000000 \\
H & -2.4751805025284400 & 2.4980403857543700 & 0.0000000000000000 \\
H & -4.6052010241949600 & 1.2501350291932400 & 0.0000000000000000 \\
H & -4.6052065994123000 & -1.2500940209299600 & 0.0000000000000000 \\
H & -2.4751910451694100 & -2.4980087127636900 & 0.0000000000000000 \\
\hline
\hline
    \end{tabular}
    \caption{Optimized molecular geometry of anthracene.}
    \label{sitab:anthr_coords}
\end{table}

\begin{table}[]
    \centering
    \begin{tabular}{c r r r}
Atom & \multicolumn{1}{c}{X} & \multicolumn{1}{c}{Y} & \multicolumn{1}{c}{Z} \\
\hline
C & 2.4390339706949600 & -0.7220998182353480 & 0.0000000000000000 \\
C & 2.4390334514808600 & 0.7221836573086860 & 0.0000000000000000 \\
C & 1.2293101341868900 & 1.4035493302690200 & 0.0000000000000000 \\
C & -0.0051050302399097 & 0.7210344271773520 & 0.0000000000000000 \\
C & 1.2293117057899200 & -1.4034668725442300 & 0.0000000000000000 \\
C & -0.0051041871428827 & -0.7209533747164580 & 0.0000000000000000 \\
C & -1.2394961678089000 & 1.4035659753980400 & 0.0000000000000000 \\
C & -2.4492336596563300 & 0.7221838380203520 & 0.0000000000000000 \\
C & -1.2394944832064300 & -1.4034863551583400 & 0.0000000000000000 \\
C & -2.4492328044807600 & -0.7221057065466090 & 0.0000000000000000 \\
C & -3.7129243095908500 & 1.4085335513923400 & 0.0000000000000000 \\
C & -4.8855259344072200 & 0.7169616390455050 & 0.0000000000000000 \\
C & -4.8855250940044300 & -0.7168863022303080 & 0.0000000000000000 \\
C & -3.7129226835789900 & -1.4084568480933300 & 0.0000000000000000 \\
C & 3.7027008620442400 & -1.4084365409309900 & 0.0000000000000000 \\
C & 3.7026991893899300 & 1.4085226820505500 & 0.0000000000000000 \\
H & 1.2291463275841600 & 2.4967427742615000 & 0.0000000000000000 \\
H & 1.2291492247771400 & -2.4966603398381900 & 0.0000000000000000 \\
H & -1.2393439460195300 & 2.4967573494589400 & 0.0000000000000000 \\
H & -1.2393410057224300 & -2.4966777509781500 & 0.0000000000000000 \\
H & -3.7109599659423300 & 2.5008968360476200 & 0.0000000000000000 \\
H & -5.8372702376126800 & 1.2510445382023300 & 0.0000000000000000 \\
H & -5.8372687807771500 & -1.2509703086198400 & 0.0000000000000000 \\
H & -3.7109571186853300 & -2.5008201333313000 & 0.0000000000000000 \\
C & 4.8753099329857700 & 0.7169590161042910 & 0.0000000000000000 \\
C & 4.8753121551267300 & -0.7168676384606020 & 0.0000000000000000 \\
H & 3.7007476432998900 & -2.5008014518682500 & 0.0000000000000000 \\
H & 3.7007441534764900 & 2.5008875006399500 & 0.0000000000000000 \\
H & 5.8270632441391600 & 1.2510272815116500 & 0.0000000000000000 \\
H & 5.8270675601919300 & -1.2509322499146700 & 0.0000000000000000 \\
\hline
\hline
    \end{tabular}
    \caption{Optimized molecular geometry of tetracene.}
    \label{sitab:tetra_coords}
\end{table}

\clearpage
\section{Sample Input Files}
\begin{figure*}
    \centering
    \includegraphics[width=1.0\linewidth]{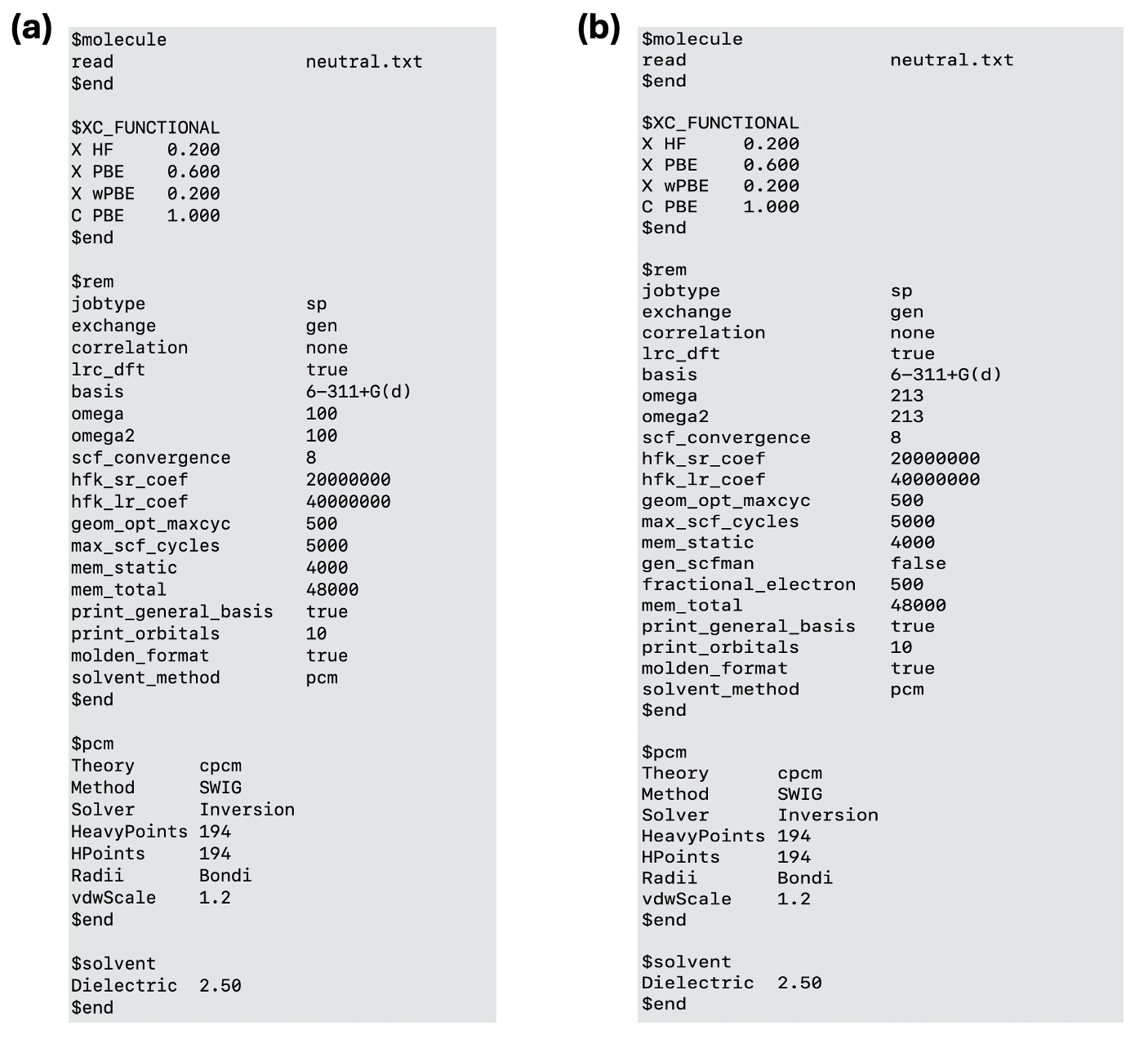}
    \caption{Sample input files used in Q-Chem 6.3 for (a) determining the $J^2$ value at a given $\omega$ ($\omega=100$) and (b) calculating deviation for PWL at a given $\omega$ ($\omega=213$). These inputs are representative of a calculation with $\alpha=0.20$ and $\epsilon=2.50$. }
    \label{sifig:sample_inputs}
    %\textcolor{red}{XXX indicate the alpha varepsilon and omega settings. XXX}
\end{figure*}